\documentclass[11pt]{article}
\usepackage{amsmath, amssymb, amsfonts, amsthm}
\usepackage[margin=1in]{geometry}
\usepackage{color}
\usepackage{graphicx}
\usepackage{enumitem}
\usepackage{thmtools}
\usepackage[hypertexnames=false, colorlinks=true,allcolors=black]{hyperref}

\newtheorem{theorem}{Theorem}[section]
\newtheorem{corollary}[theorem]{Corollary}
\newtheorem{lemma}[theorem]{Lemma}
\newtheorem{proposition}[theorem]{Proposition}

\declaretheorem[style=definition, sibling=theorem, qed=$\diamond$]{definition}
\declaretheorem[style=remark, sibling=theorem, qed=$\diamond$]{remark}

\newcommand{\R}{\mathbb{R}}
\newcommand{\N}{\mathbb{N}}
\newcommand{\Q}{\mathbb{Q}}

\newcommand{\hK}{\widehat{K}}
\newcommand{\hL}{\widehat{\mathcal{L}}}

\title{Non-uniform rods and a family of Fourier quasicrystals with a common spectrum}
\author{Gregory Berkolaiko\\
  \small Department of Mathematics, Texas A\&M University,\\
  \small College Station, TX 77843-3368, USA}
\date{}

\begin{document}

\maketitle

\begin{center}
  \textit{Dedicated to Uzy Smilansky, my dear friend and mentor, on the
    occasion of his 85th birthday.}
\end{center}

\begin{abstract}
  We construct a continuous family of simple self-adjoint operators whose
  wavenumber density is a Fourier quasicrystal supported on a Delone
  set for every value of the parameters.  Namely, the Fourier
  transform of the wavenumber density is a pure-point distribution
  supported on a discrete set, the so-called spectrum of the
  quasicrystal.  Moreover, when a subset of the parameters varies
  continuously, the spectrum stays the same with probability~$1$.

  The underlying model is the Laplacian on a quasi-one-dimensional rod
  with variable but piecewise constant cross-section.
\end{abstract}

\section{Introduction and the main result}

\subsection{Fourier quasicrystals}

\begin{definition}
  \label{def:Delone}
  A set $S \subset \mathbb{R}$ is a \emph{Delone set} if it is
  uniformly discrete (any two points are separated by at least some
  $r>0$) and relatively dense (every interval of some fixed length $R$
  contains at least one point).
\end{definition}

\begin{definition}
  \label{def:FQ}
  A discrete set $K\subseteq\R$ is a \emph{Fourier quasicrystal}
  (FQ) if there exists a discrete set $\hK\subseteq\R$ and
  non-zero complex coefficients $(c_{\xi})_{\xi\in\hK}$, called the
  \emph{spectrum} and the \emph{Fourier coefficients} of $K$,
  respectively, such that
  \begin{enumerate}[topsep=2pt]
  \item the sum $\mu = \sum_{k\in K}\delta_k$ is a tempered
    distribution whose Fourier transform is
    \begin{equation}
      \label{eq:FTmu}
      \hat\mu = \sum_{\xi\in\hK} c_{\xi}\delta_\xi,
    \end{equation}
  \item the measure $\lvert\hat\mu\rvert = \sum_{\xi\in\hK}\lvert c_\xi\rvert\delta_\xi$
    is also a tempered distribution (equivalently, the growth bound
    \eqref{eq:growth_def} holds).
  \end{enumerate}
\end{definition}

We call an FQ \emph{Delone} if its support $K$ is a Delone set.  The
key feature of a Fourier quasicrystal is that \emph{both} $\mu$ and its
Fourier transform $\hat\mu$ are atomic, that is, sums of point masses.
For a \emph{periodic} Delone set $K$, that is, $K+\tau=K$ for some
$\tau>0$, this is automatic by the Poisson
summation formula.  The existence of \emph{non-periodic} Delone FQs
remained open until the first construction was given by Kurasov and
Sarnak \cite{KurSar_jmp20}.
They observed that the trace formula
discovered independently by Roth \cite{Rot_incol84} and by Kottos and
Smilansky \cite{KotSmi_prl97,KotSmi_ap99} provides a ready example of
an FQ for every metric graph with Neumann--Kirchhoff vertex
conditions.  For rationally independent edge lengths, all graphs
except for the interval have eigenvalue near-multiplicities \cite{Alo_jdam24,BarGas_jsp00,CdV_ahp15}, ruling out Delone
support.  However, the secular equation for the lasso graph contains a
factor that does provide Delone support \cite{KurSar_jmp20}.

In this note we construct a \emph{continuous family} of Delone FQs
with varying $K$ which, with probability~$1$, have the \emph{same}
$\hK$.  The quasicrystals we
construct are based on the wavenumber spectrum of simple self-adjoint
operators: $-d^2/dx^2$ in a weighted $L^2$ space on an interval, with
a piecewise-constant weight.  This is a simple generalization of the
lasso example of \cite{KurSar_jmp20}: its spectrum is recovered when the
weight takes just two values, 1 and 2.

\subsection{Main result}

Given positive sequences $\ell = \{\ell_j\}_{j=1}^N$ and
$w = \{w_j\}_{j=1}^N$, let
\begin{equation}
  \label{eq:partition}
  x_0=0, \quad x_1=\ell_1, \quad x_2 = \ell_1+\ell_2,
  \quad\ldots\quad x_N=\ell_1+\dots+\ell_N =: L,
\end{equation}
and let
\begin{equation}
  \label{eq:weight}
  w(x)=w_j \qquad\text{for } x\in(x_{j-1},x_j),\quad 1\leq j\leq N.
\end{equation}
In the weighted space with inner product
$\langle u,v\rangle_w=\int_0^Lw\,u\bar v\,dx$, consider the self-adjoint
operator $H_{\ell,w}$ associated with the quadratic form
\begin{equation}
  \label{eq:qform}
  Q[u] = \int_0^L w(x)\,\lvert u'(x)\rvert^2\,dx, \qquad u\in H^1_0([0,L]).
\end{equation}
Equivalently, its eigenvalue problem is the generalized
Sturm--Liouville problem
\begin{equation}
  \label{eq:SL}
  -\frac{d}{dx}\left( w(x) \frac{du}{dx} \right) = k^2 w(x) u(x)
\end{equation}
on each segment, with Dirichlet conditions $u(0)=u(L)=0$ and with $u$
and the \emph{flux} $wu'$ continuous at every $x_j$, $1\leq j\leq N-1$.
See \eqref{eq:quantum_graph_helmholtz}--\eqref{eq:y_prime_jump_condition}
for the quantum graph interpretation of \eqref{eq:SL}.

The operator $H_{\ell,w}$ is positive with discrete spectrum, which we
denote $\{k_j^2\}_{j=1}^\infty$.  Merging two adjacent segments with
equal weights does not change the operator; we therefore assume
throughout that $w_j\neq w_{j+1}$ for $1\leq j\leq N-1$.  We also assume
that $w$ is not constant, so that $N\geq2$; for constant $w$ the rod is
uniform and $K=(\pi/L)\mathbb{Z}$ is periodic.

Below, $\N=\{1,2,\ldots\}$ denotes the positive integers and $\Q$ the
rationals; for a set $S\subset\R$, $\dim_\Q S$ is the dimension of the
linear span of $S$ over $\Q$.  Our convention for the Fourier
transform is $\hat g(\xi) = \int_\R g(x)e^{-i\xi x}\,dx$.

\begin{theorem}
  \label{thm:main}
  The set $K = K_{\ell,w} = \{\ldots, -k_2, -k_1, 0, k_1, k_2, \ldots\}$
  is a Fourier quasicrystal with the following properties:
  \begin{enumerate}
  \item $K_{\ell,w}$ are Delone sets for all $\ell$ and $w$.
  \item For every $w$, $K_{\ell,w}$ is periodic if and only if the
    lengths $\ell_1,\ldots,\ell_N$ are pairwise commensurable.
  \item For any $w$ the spectrum $\hK_{\ell,w}$ is a subset of
    \begin{equation}
      \label{eq:spectrumK}
      \hL_{\ell} = \{0\} \cup \left\{ \pm\sum_{j=m}^M 2n_j \ell_j \quad \Big| \quad
        1\leq m \leq M \leq N \text{ and } n_j \in \N \right\},
    \end{equation}
    which is independent of $w$.
  \item If $\ell_1,\ldots,\ell_N$ are linearly independent over $\Q$,
    then
    \begin{equation}
      \label{eq:Khat_equals_Lhat}
      \hK_{\ell,w}=\hL_\ell
    \end{equation}
    on a generic (residual, full-measure) subset of positive weights
    $w$.  This subset can be chosen independently of $\ell$ and
    invariant under $w\mapsto\lambda w$, $\lambda>0$.
  \end{enumerate}
\end{theorem}

\begin{figure}[t]
  \centering
  \includegraphics[width=0.9\textwidth]{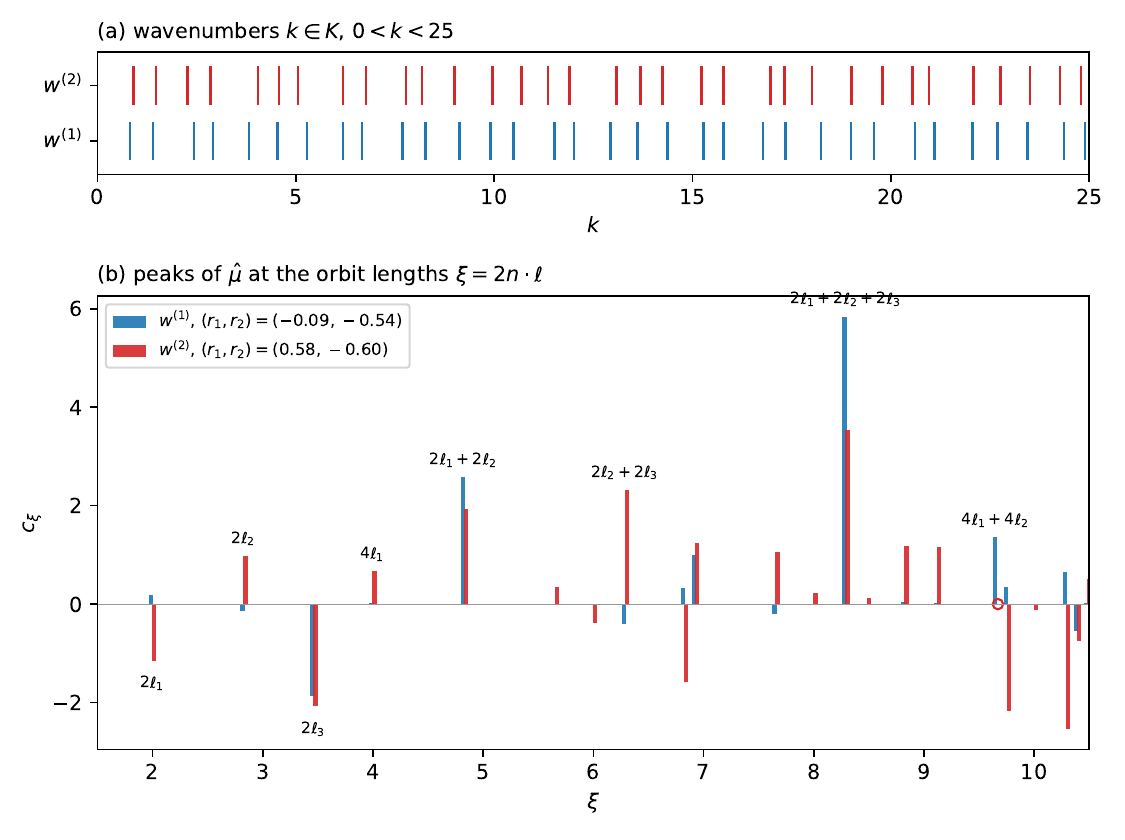}
  \caption{(a) The sets $K$ for $N=3$, $\ell=(1,\sqrt2,\sqrt3)$, and
    two weights, $w^{(1)}=(1,1.2,4)$ and $w^{(2)}=(2+\sqrt3,1,4)$.
    (b) The coefficients $c_\xi$ of $\hat\mu$, computed numerically from
    the points of $K$ in $[0,1500]$ (about $2000$ points for each $w$),
    with a Hann window; they sit at the same orbit
    lengths $\xi=2n\cdot\ell$ for both weights, and agree with
    \eqref{eq:c_xi_indep} to within $10^{-5}$.  For $w^{(2)}$ we have
    $r_1=1/\sqrt3$, and the peak at $4\ell_1+4\ell_2$ vanishes (open
    circle), since $a_{(2,2,0)}$ is proportional to $3r_1^2-1$.}
  \label{fig:spectrum_ft}
\end{figure}

\begin{remark}
  \label{rem:K_dep_w}
  The elements of $\hL_\ell$ are the lengths of the periodic orbits on
  the interval (Lemmas~\ref{lem:orbits} and~\ref{lem:minimal_orbits}).
  The set $K$ as well as the
  amplitudes of the peaks in $\hat{\mu}$ do, in general, vary with $w$;
  see Figure~\ref{fig:spectrum_ft}.
\end{remark}

\begin{remark}
  \label{rem:dimQ}
  If $\ell_1,\ldots,\ell_N$ are linearly independent over $\Q$, then
  $\hK_{\ell,w}\supseteq2\ell_j\mathbb{Z}$ for every $j$: by
  Lemma~\ref{lem:orbits}, $2n\ell_j$ is the length of exactly one
  periodic orbit, and its amplitude does not vanish.  Hence
  $\dim_\Q\hK_{\ell,w}=N$ and $\hK_{\ell,w}$ is relatively dense; but
  it is not uniformly discrete.  Indeed, Lev and Olevskii
  \cite{lev2015quasicrystals}, proving a conjecture of Lagarias
  \cite{lagarias2000mathematical}, showed that an FQ with uniformly
  discrete support and spectrum is periodic, while $K_{\ell,w}$ is
  Delone but not periodic by Theorem~\ref{thm:main}(1),(2).
\end{remark}

\begin{remark}
  \label{rem:AV}
  Using the explicit form \eqref{eq:F_explicit} of the secular
  polynomial one can check that $F$ is irreducible and is not a
  binomial.  If $\ell_1,\ldots,\ell_N$ are linearly independent over
  $\Q$, the results of \cite[Thm.~1.5(2) and Prop.~7.2(2)]{AloVin_rmi24},
  see also \cite[Thm.~6.7]{AloKumKurVin_im25}, then give, for every
  $m\in\N$, a constant $c(m)$ such that
  $\lvert K_{\ell,w}\cap\Gamma\rvert\leq c(m)$ for every set
  $\Gamma\subset\R$ with $\dim_\Q\Gamma\leq m$.  In particular,
  $\dim_\Q K_{\ell,w}=\infty$, and every arithmetic progression contains
  at most $c(2)$ points of $K_{\ell,w}$; for the lasso graph this
  sharpens \cite[Thm.~2(ii),(iii)]{KurSar_jmp20}.
\end{remark}

\begin{remark}
  \label{rem:zero_in_K}
  The point $0$ is not an eigenvalue of $H_{\ell,w}$, but it has to be
  included in $K$: it is a simple zero of the secular function
  (Lemma~\ref{lem:zeros}), and without it the Fourier transform of
  $\sum_{k\in K}\delta_k$ would acquire the constant term $-1$, which is
  not pure point.  The correct treatment of the point $k=0$ in the
  trace formula goes back to Kurasov and Nowaczyk
  \cite{KurNow_jpa05,KurNow_opm10}, see also \cite{FulKucWil_jpa07}.
\end{remark}

\begin{remark}
  \label{rem:Neumann}
  Theorem~\ref{thm:main} extends to a Neumann condition $u'=0$ at
  either end, or at both, which for the heat equation of
  Section~\ref{sec:physical} describes an insulated end.  The proofs
  go through with minor changes.
\end{remark}

\subsection{What is new}
\label{sec:novelty}

Parts (1) and (2) of Theorem~\ref{thm:main} are of a known type: the
Delone property and non-periodicity were established for the lasso
graph by Kurasov and Sarnak \cite{KurSar_jmp20}, and for zero sets of
Lee--Yang polynomials restricted to rationally independent directions
they follow from the work of Alon and Vinzant \cite{AloVin_rmi24} and
of Alon, Kummer, Kurasov and Vinzant \cite{AloKumKurVin_im25}, which
rests on Laurent's theorem on the Lang conjecture for tori
\cite{Lau_im84}.  Our proof of (2) is elementary and does not require
rational independence.

The new feature is parts (3) and (4): the rods $H_{\ell,w}$ with fixed
lengths $\ell$ and varying weights $w$ form a continuous family of
Fourier quasicrystals $K_{\ell,w}$ whose spectra all lie in the same
set $\hL_\ell$.  The sets $K_{\ell,w}$ and the Fourier coefficients
$c_\xi$ change with $w$, and individual coefficients can vanish, but
for rationally independent lengths all of them are non-zero with
probability~$1$, so that the spectrum is the whole of $\hL_\ell$.

\subsection*{Acknowledgements}

The computations, the figures and some of the literature search for
this paper were done with the assistance of Claude Opus 5.5
(Anthropic), which also found the proofs of the periodicity criterion,
Theorem~\ref{thm:main}(2), and of Lemma~\ref{lem:growth}; the author checked all of it and takes full
responsibility for the content.  This work was partially supported by the National
Science Foundation under grants DMS-2247473 and DMS-2510345.  I thank
Peter Sarnak for his encouragement, and Lior Alon for many discussions
of Lee--Yang polynomials and Fourier quasicrystals, and for pushing me
to establish the full support property, Theorem~\ref{thm:main}(4).
Above all, I thank Uzy Smilansky for his mentorship and friendship over
many years.  Uzy, \emph{ad me'ah ve'esrim}, or better still, may you
live until \emph{I am} 120!

\section{The operator and its physical meaning}
\label{sec:physical}

\begin{figure}[t]
  \centering
  \includegraphics[width=0.85\textwidth]{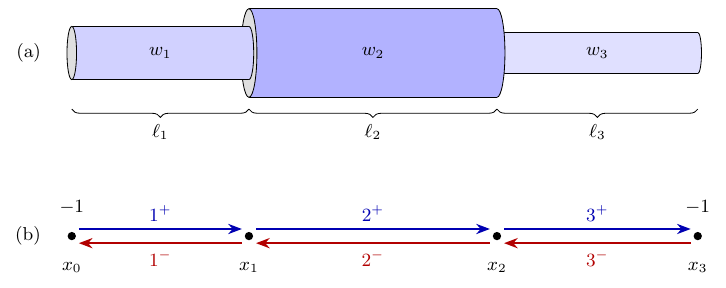}
  \caption{(a) A rod with piecewise constant cross-section $w_j$ on
    segments of length $\ell_j$, here $N=3$.  (b) The corresponding
    quantum graph: the directed bonds $j^\pm$ of
    Section~\ref{sec:bond_S}, with Dirichlet reflection $-1$ at the
    ends.}
  \label{fig:rod}
\end{figure}

Equation \eqref{eq:SL} models several physical phenomena. A prime example is the diffusion of heat in a quasi-one-dimensional rod of variable cross-section $A(x)$ (Figure~\ref{fig:rod}(a)). If the material properties are uniform, the temperature $T(x,t)$ evolves according to:
\begin{equation}
  \label{eq:heat_eq}
    \rho c A(x) \frac{\partial T}{\partial t} = \frac{\partial}{\partial x} \left( \kappa A(x) \frac{\partial T}{\partial x} \right)
\end{equation}
where $\rho, c, \kappa$ are material constants. By setting $w(x) = A(x)$
and using separation of variables,
\begin{equation}
  \label{eq:heat_separation}
  T(x,t) = u(x)\,e^{-\lambda' t}, \qquad \lambda' = \frac{\kappa}{\rho c}\,k^2,
\end{equation}
we recover \eqref{eq:SL}. The
numbers $\lambda'$ are the decay rates of the thermal modes, and
the eigenfunctions $u(x)$ are the spatial profiles of these modes.

The weighted Sturm-Liouville problem can be transformed into a more
standard spectral problem for the Laplacian $-d^2/dx^2$, which will be
self-adjoint in the unweighted space $L^2([0,L])$ at the cost of
different matching conditions at the partition points.
This is a \emph{quantum graph} model where a particle moves freely on
the edges $(x_{j-1},x_j)$, but its wave function undergoes jumps in
both the value and the derivative at each $x_j$.

Using the substitution $y(x) = \sqrt{w(x)}\, u(x)$,
on any subinterval $(x_{j-1}, x_j)$ where $w(x) = w_j$ is constant,
Sturm-Liouville equation \eqref{eq:SL} reduces to the standard
Helmholtz equation for $y(x)$:
\begin{equation}
    -\frac{d^2y}{dx^2}(x) = k^2 y(x) \label{eq:quantum_graph_helmholtz}
\end{equation}
At an interface $x_j$ between regions with weights $w_j$ (left) and $w_{j+1}$ (right), the conditions are:
\begin{align}
    \sqrt{w_{j+1}} \, y(x_j^-) - \sqrt{w_j} \, y(x_j^+) &= 0 \label{eq:y_jump_condition} \\
    \sqrt{w_j} \, y'(x_j^-) - \sqrt{w_{j+1}} \, y'(x_j^+) &= 0 \label{eq:y_prime_jump_condition}
\end{align}
The Dirichlet conditions $y(0)=y(L)=0$ are still enforced.

Finally, our model with integer $w_j$ can be obtained as a
\emph{symmetrization of a radial (or spherically homogeneous) graph}.
A specific example of a radial tree was treated by Naimark and
Solomyak \cite{NaiSol_plms00}, but the same procedure is known to
result in a self-adjoint quantum graph in more general examples, as a
``quotient by a representation'' introduced in
\cite{BanParBen_jpa09,ParBan_jga10} and studied in
\cite{BanBerJoyLiu_jam26} (see also \cite{BreKel_om13} for a study of
discrete radial graphs).  One particular family of radial graphs is the
uniform pumpkin chains \cite{K2M2_ahp16}, with the lasso graph of
\cite{KurSar_jmp20} being the second simplest example.

\section{Example: A Two-Segment Rod}
\label{sec:two_segment}

We illustrate the main result with the simplest non-trivial case: a
rod on $[0, L]$ with $L = \ell_1+\ell_2$ and a piecewise constant weight
function $w(x)$ with general positive values $w_1$ and $w_2$. The
equation for the eigenmodes is $-u'' = k^2 u$ on each segment, with
the endpoint conditions $u(0)=0$ and $u(L)=0$.

The endpoint conditions simplify the general solutions on each
segment:
\begin{align}
  u_1(x) &= A \sin(kx), & x &\in [0, \ell_1], \label{eq:two_seg_u1}\\
  u_2(x) &= B \sin(k(L-x)), & x &\in (\ell_1, L]. \label{eq:two_seg_u2}
\end{align}
At the interface $x=\ell_1$ we require continuity of $u$ and of the
flux $wu'$.  Using $L-\ell_1 = \ell_2$, continuity of $u$ gives
\begin{equation}
  \label{eq:two_seg_cont}
  A \sin(k\ell_1) - B \sin(k\ell_2) = 0,
\end{equation}
and continuity of the flux, $w_1 u'_1(\ell_1) = w_2 u'_2(\ell_1)$, gives
\begin{equation}
  \label{eq:two_seg_flux}
  w_1 A\cos(k\ell_1) + w_2 B\cos(k\ell_2) = 0.
\end{equation}
The system \eqref{eq:two_seg_cont}--\eqref{eq:two_seg_flux} has a
non-trivial solution $(A,B)$ if and only if its determinant vanishes:
\begin{equation}
  \label{eq:secular_dd_tan_gen}
  w_2 \sin(k\ell_1) \cos(k\ell_2) + w_1 \cos(k\ell_1) \sin(k\ell_2) = 0.
\end{equation}
In the variables $\theta_j=2k\ell_j$, the solutions of
\eqref{eq:secular_dd_tan_gen} form the curve on the torus shown in
Figure~\ref{fig:torus}.  To express this algebraically, we expand the trigonometric functions
in complex exponentials $\zeta_1 = e^{2ik\ell_1}$ and $\zeta_2 =
e^{2ik\ell_2}$ leading to the compact polynomial form:
\begin{equation}
  (w_1+w_2)(1-\zeta_1 \zeta_2) + (w_1-w_2)(\zeta_1 - \zeta_2) = 0
  \label{eq:secular_dd_poly_gen}
\end{equation}
Taking $w_1=1$, $w_2=2$ and substituting $\zeta_1=z_1$, $\zeta_2 = z_2^2$ we
recover the lasso example of \cite{KurSar_jmp20}.

\section{The Roth--Kottos--Smilansky trace formula}
\label{sec:trace}

In this section we review the trace formula for $K$, which together
with Section~\ref{sec:Delone} shows that $K$ is a Fourier quasicrystal
with spectrum contained in $\hL_\ell$, as stated in
Theorem~\ref{thm:main}(3).  This is the trace formula of
Roth \cite{Rot_incol84} and Kottos--Smilansky
\cite{KotSmi_prl97,KotSmi_ap99}; see \cite{GnuSmi_ap06} for a review
and \cite[Sec.~3.7]{BerKuc_graphs} for a rigorous treatment.  Roth
derived it for the standard (Neumann--Kirchhoff) vertex conditions;
Kottos and Smilansky, independently, for general vertex scattering
matrices, which is the form we need.  The contribution of $k=0$ was
clarified in \cite{KurNow_jpa05,FulKucWil_jpa07}, a rigorous version
for general self-adjoint vertex conditions was given by Bolte and
Endres \cite{BolEnd_ahp09}, and Kurasov and Sarnak \cite{KurSar_jmp20}
derived the formula for zero sets of stable polynomials.

\subsection{The bond scattering matrix}
\label{sec:bond_S}

We work with the quantum graph form
\eqref{eq:quantum_graph_helmholtz}--\eqref{eq:y_prime_jump_condition}
of the problem; for the general construction of the bond scattering
matrix see the survey \cite{GnuSmi_ap06} and
\cite[Secs.~2.2 and~2.4.2]{BerGnu_prep26}.  Each segment $e_j=(x_{j-1},x_j)$ carries two
directed bonds: $j^+$ (pointing right) and $j^-$ (pointing left).  For
$k\neq0$, every solution of \eqref{eq:quantum_graph_helmholtz} on
$e_j$ can be written as
\begin{equation}
  \label{eq:plane_waves}
  y(x) = a_{j^+}e^{ik(x-x_{j-1})} + a_{j^-}e^{ik(x_j-x)},
  \qquad x\in e_j,
\end{equation}
where $a_b$ is the amplitude of the wave on the bond $b$ at the
starting point of $b$.  A wave arriving at $x_j$, $1\leq j\leq N-1$,
from the left is reflected with coefficient $r_j$ and transmitted with
coefficient $t_j$; a wave arriving from the right is reflected with
coefficient $-r_j$ and transmitted with coefficient $t_j$.  Here
\begin{equation}
  \label{eq:r_t}
  r_j = \frac{w_j-w_{j+1}}{w_j+w_{j+1}},
  \qquad
  t_j = \frac{2\sqrt{w_jw_{j+1}}}{w_j+w_{j+1}} = \sqrt{1-r_j^2},
\end{equation}
as follows by substituting \eqref{eq:plane_waves} into
\eqref{eq:y_jump_condition}--\eqref{eq:y_prime_jump_condition}.  Thus
the vertex scattering matrix
\begin{equation}
  \label{eq:sigma_j}
  \sigma_j = \begin{pmatrix} r_j & t_j\\ t_j & -r_j\end{pmatrix}
\end{equation}
is real orthogonal.  At the endpoints $x_0$ and $x_N$ the Dirichlet condition
reflects with coefficient $-1$.  It is convenient to set
\begin{equation}
  \label{eq:r_ends}
  r_0 = 1, \qquad r_N = -1,
\end{equation}
so that the reflection from the right at $x_0$ is $-r_0$ and the
reflection from the left at $x_N$ is $r_N$, consistently with the
interior vertices.

Assembling the matrices $\sigma_j$ and the Dirichlet reflections, we
obtain the $2N\times2N$ \emph{bond scattering matrix} $S$: its entry $S_{b'b}$ is the coefficient with
which a wave arriving along $b$ is scattered into $b'$ (it is zero
unless $b$ ends where $b'$ starts).  $S$ is real orthogonal and
independent of $k$; in other words, the vertex conditions are scale
invariant.  Let
\begin{equation}
  \label{eq:Z_U}
  Z(k)=\operatorname{diag}\big(e^{ik\ell_b}\big),\quad \ell_{j^\pm}=\ell_j,
  \qquad U(k)=Z(k)S.
\end{equation}
The matching conditions
at all vertices are equivalent to $a = SZ(k)a$, and therefore $k\neq0$
is an eigenvalue wavenumber if and only if $k$ is a zero of the
\emph{secular function}
\begin{equation}
  \label{eq:secular_function}
  f(k) = \det\big(I-U(k)\big) = \det\big(I - Z(k)S\big),
\end{equation}
which is the quantization condition of Kottos and Smilansky
\cite{KotSmi_prl97,KotSmi_ap99}; see also von Below
\cite{Bel_laa85}.

\subsection{The secular polynomial}

Since the
graph is a path, every cycle traverses each segment equally
often in both directions and $f$ depends on $k$ through
$\zeta_j=e^{2ik\ell_j}$ only.

\begin{lemma}
  \label{lem:secular_poly}
  We have $f(k) = F\big(e^{2ik\ell_1},\ldots,e^{2ik\ell_N}\big)$, where
  \begin{equation}
    \label{eq:F_explicit}
    F(\zeta_1,\ldots,\zeta_N)
    = \sum_{A\subseteq\{1,\ldots,N\}} \;
    \prod_{[a,b]} r_{a-1}r_b \; \prod_{j\in A} \zeta_j,
  \end{equation}
  and the inner product is over the maximal runs $[a,b] =
  \{a,a+1,\ldots,b\}$ of consecutive integers contained in $A$.  In
  particular, $F$ is affine in each variable, $F(0)=1$, and, since
  $r_j\neq0$ for all $j$, all $2^N$ monomials appear in $F$ with
  non-zero coefficients.
\end{lemma}

\begin{proof}
  By the pseudo-orbit expansion \cite[Thm.~1, Eq.~(30)]{BanHarJoy_jpa12},
  \begin{equation}
    \label{eq:det_cycles}
    \det(I-ZS) = \sum_{\{C_1,\ldots,C_q\}} \prod_{i=1}^q
    \big(-\operatorname{wt}(C_i)\big),
  \end{equation}
  where the sum is over collections of disjoint cycles (irreducible
  pseudo-orbits) in the directed graph on the bonds (with an edge $b\to b'$ whenever $b'$ starts
  where $b$ ends),
  and $\operatorname{wt}(C)$ is the product of the entries $z_{b'}S_{b'b}$
  along $C$, with $z_b = e^{ik\ell_b}$.  A cycle visits each directed
  bond at most once, and every segment is crossed equally often to the
  right and to the left.  Hence a cycle covers a run of segments
  $[a,b]$, travels from $x_{a-1}$ to $x_b$ transmitting at each
  interior vertex, reflects at $x_b$, travels back and reflects at
  $x_{a-1}$.  Its weight is
  \begin{equation}
    \label{eq:cycle_weight}
    \operatorname{wt}(C) = -r_{a-1}r_b \prod_{j=a}^{b-1}t_j^2
    \prod_{j=a}^{b}\zeta_j.
  \end{equation}
  A collection of disjoint cycles corresponds to a set $A$ of segments
  together with a decomposition of $A$ into consecutive runs.  Fix $A$
  and a maximal run $[a,b]\subseteq A$.  At every vertex $x_j$, $a\leq
  j<b$, the run is either cut (contributing $r_j\cdot r_j$, from the
  end of one run and the start of the next) or not (contributing
  $t_j^2$).  Since $r_j^2+t_j^2=1$, summing over all decompositions
  leaves $r_{a-1}r_b$, which gives \eqref{eq:F_explicit}.
\end{proof}

For example, for $N=2$ we get
\begin{equation}
  \label{eq:F_N2}
  F = 1 + r_1\zeta_1 - r_1\zeta_2 - \zeta_1\zeta_2,
  \qquad r_1=\frac{w_1-w_2}{w_1+w_2},
\end{equation}
which is \eqref{eq:secular_dd_poly_gen} divided by $w_1+w_2$.  For
$N=2,3$, the secular equation of a chain with Dirichlet ends was
written out explicitly in \cite[Eqs.~(59) and~(64)]{BluDabJen_pre02}.

\begin{lemma}
  \label{lem:LeeYang}
  The polynomial $F$ has no zeros in the open polydisc
  $\{\lvert \zeta_j\rvert<1\ \forall j\}$ or in the exterior polydisc
  $\{\lvert \zeta_j\rvert>1\ \forall j\}$; that is, $F$ is a
  \emph{Lee--Yang polynomial} in the sense of
  \cite{KurSar_jmp20,AloVin_rmi24}.  Moreover, for all $k\in\mathbb{C}$,
  \begin{equation}
    \label{eq:self_reciprocal}
    f(k) = \det(S)\, e^{2ikL} f(-k).
  \end{equation}
\end{lemma}

\begin{proof}
  The proof of Lemma~\ref{lem:secular_poly} applies to any diagonal
  $Z=\operatorname{diag}(z_b)$ with $z_{j^+}z_{j^-}=\zeta_j$, so
  $F(\zeta)=\det(I-ZS)$ for every $\zeta$.  In the open polydisc we may take
  all $\lvert z_b\rvert<1$, and then $\lVert ZS\rVert<1$ because $S$ is
  orthogonal.
  Identity \eqref{eq:self_reciprocal} and its polynomial form
  \begin{equation}
    \label{eq:self_reciprocal_poly}
    F(\zeta) = \det(S)\,\Big(\prod_{j=1}^N \zeta_j\Big)\,F(1/\zeta)
  \end{equation}
  follow from $S^{-1}=S^T$, see
  \cite{KotSmi_ap99,KurSar_jmp20}, cf.\ \cite[Lemma~3.7.3]{BerKuc_graphs};
  the latter excludes zeros in the exterior polydisc.
\end{proof}

The zeros of $f$ are controlled by the following monotonicity
property of the eigenphases, which goes back to Kottos and Smilansky
\cite[Eq.~(70)]{KotSmi_ap99}.

\begin{lemma}[\cite{KotSmi_ap99,Gri_pams13,BerWin_tams10,BerKuc_graphs}]
  \label{lem:eigenphases}
  Let $V$ be a unitary $2N\times2N$ matrix and
  $\hat\ell=\operatorname{diag}(\ell_b)$ with all $\ell_b>0$.  The
  eigenvalues $e^{i\theta_1(k)},\ldots,e^{i\theta_{2N}(k)}$ of
  $e^{ik\hat\ell}V$, $k\in\R$, can be chosen analytic in $k$, and
  $\min_b\ell_b\leq\theta_i'(k)\leq\max_b\ell_b$.  Consequently, the
  order of a real zero $k_0$ of $\det\big(I-e^{ik\hat\ell}V\big)$ equals
  $\dim\ker\big(I-e^{ik_0\hat\ell}V\big)$.
\end{lemma}

The bounds on $\theta_i'$ are \cite[Lemma~4.1]{BerWin_tams10} and
\cite[Lemma~3.7.2]{BerKuc_graphs}, see also \cite{Gri_pams13}; the last
statement follows from
\begin{equation}
  \label{eq:det_eigenphases}
  \det\big(I-e^{ik\hat\ell}V\big)=\prod_{i=1}^{2N}\big(1-e^{i\theta_i(k)}\big),
\end{equation}
as in the proof of \cite[Thm.~3.7.1]{BerKuc_graphs}.

It is useful to embed $f$ into a family of functions.  Let
$\mathbb{T}^N=(\R/2\pi\mathbb{Z})^N$.  For $\theta\in\mathbb{T}^N$ let
$D_\theta$ be the diagonal matrix with the entry $e^{i\theta_j/2}$ on
both bonds $j^\pm$, and let
\begin{equation}
  \label{eq:f_theta}
  f_\theta(k)=\det\big(I-e^{ik\hat\ell}D_\theta S\big)
  =F\big(e^{i(\theta_1+2k\ell_1)},\ldots,e^{i(\theta_N+2k\ell_N)}\big),
\end{equation}
where the second equality holds as in the proof of
Lemma~\ref{lem:secular_poly}.  Thus $f_0=f$.

\begin{lemma}
  \label{lem:zeros}
  The zeros of $f$ are real, and the zero set of $f$ is exactly $K$,
  including the point $k=0$.  Moreover, for every $\theta\in\mathbb{T}^N$,
  all real zeros of $f_\theta$ are simple; in particular, all zeros of
  $f$ are simple.
\end{lemma}

\begin{proof}
  Non-real zeros of $f$ are excluded by Lemma~\ref{lem:LeeYang}.  For
  $k_0\neq0$, the map $a\mapsto y$ given by \eqref{eq:plane_waves} is
  injective and identifies $\ker(I-U(k_0))$ with the eigenspace of
  $k_0^2$, which is at most one-dimensional by uniqueness for the ODE:
  a solution of \eqref{eq:SL} with $u(0)=0$ is determined by
  $w(0)u'(0)$.  Hence the non-zero zeros of $f$ are the points of $K$
  other than $0$.  Comparing the coefficients of $\zeta_1\cdots \zeta_N$ on the
  two sides of \eqref{eq:self_reciprocal_poly} gives
  $r_0r_N=\det(S)$, that is $\det(S)=-1$; then
  \eqref{eq:self_reciprocal_poly} at $\zeta=(1,\ldots,1)$ gives
  $F(1,\ldots,1)=0$, so $f(0)=0$.

  Let $k_0$ be a real zero of $f_\theta$.  By
  Lemma~\ref{lem:eigenphases} with $V=D_\theta S$, its order is
  $\dim\ker\big(I-e^{ik_0\hat\ell}D_\theta S\big)$.  Choose $\ell'_j>0$
  with $e^{i\ell'_j}=e^{i(k_0\ell_j+\theta_j/2)}$.  Then
  $e^{ik_0\hat\ell}D_\theta S$ is the matrix $U(1)$ of the rod
  $H_{\ell',w}$, whose kernel is at most one-dimensional by the first
  part of the proof applied to this rod at $k=1$.
\end{proof}

\begin{remark}
  \label{rem:char}
  A transfer-matrix computation, using Lemma~\ref{lem:secular_poly},
  shows that
  \begin{equation}
    \label{eq:char}
    f(k) = -2i\,e^{ikL}\,k\,u(L,k)\prod_{j=1}^{N-1}\frac{2w_{j+1}}{w_j+w_{j+1}},
  \end{equation}
  where $u(x,k)$ is the solution of \eqref{eq:SL} with
  $u(0)=0$ and $u'(0)=1$.  This is an analogue of the theorem of Levit
  and Smilansky \cite{LevSmi_pams77}, who showed that $u(L,k)/u(L,0)$
  is a ratio of spectral determinants (for smooth $w$); relations
  between $\det(I-U(k))$ and
  spectral determinants of quantum graphs are given in
  \cite{AkkComDes_ap00,HarKirTex_jpa12}.
\end{remark}

\subsection{Periodic orbits on the rod}

A \emph{periodic orbit} $p$ is a closed walk $b_1\to b_2\to\cdots\to
b_n\to b_1$ on the directed bonds in which each $b_{i+1}$ starts where
$b_i$ ends, so that every step is a transmission or a reflection at a
vertex, considered up to cyclic shifts, as in
\cite[Def.~3.7.8]{BerKuc_graphs}.  This definition does not
depend on $w$.  Its length
and amplitude are
\begin{equation}
  \label{eq:orbit_length_amplitude}
  \ell_p = \sum_{i=1}^n\ell_{b_i}, \qquad
  A_p=\prod_{i=1}^n S_{b_{i+1}b_i} \quad (b_{n+1}=b_1),
\end{equation}
and $\nu_p$ is its repetition number, so that $p$ is a $\nu_p$-fold repetition of a
primitive orbit $\bar p$ of length $\ell_{\bar p}=\ell_p/\nu_p$.

\begin{lemma}
  \label{lem:orbits}
  Let $p$ be a periodic orbit.  The set of segments traversed by $p$
  is a run $[m,M]$, and each segment $e_j$, $m\leq j\leq M$, is
  traversed $n_j\geq1$ times in each direction.  Consequently,
  $\ell_p = \sum_{j=m}^M 2n_j\ell_j \in \hL_\ell$.  The amplitude $A_p$
  is a polynomial in $r_1,\ldots,r_{N-1}$.
\end{lemma}

\begin{proof}
  The walk moves along a path graph, so the set of visited segments is
  connected, and each segment is crossed to the right as often as to
  the left.  At each interior vertex the number of transmissions
  equals the number of crossings of that vertex, which is even;
  therefore $t_j$ enters $A_p$ only through $t_j^2=1-r_j^2$.
\end{proof}

\begin{figure}[t]
  \centering
  \includegraphics[width=0.9\textwidth]{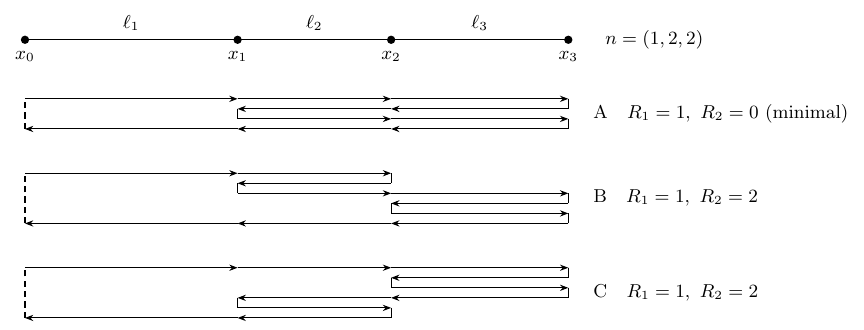}
  \caption{The periodic orbits with traversal numbers $n=(1,2,2)$ on a
    rod with $N=3$, redrawn after \cite[Fig.~1]{SchSmi_prl00}.  $R_j$
    is the number of reflections at the interior vertex $x_j$.}
  \label{fig:orbits}
\end{figure}

We write $n(p) = (n_1,\ldots,n_N)$ for the \emph{traversal numbers}
of $p$, with $n_j=0$ outside $[m,M]$; see Figure~\ref{fig:orbits} for
an example.  Expanding the logarithm of
\eqref{eq:det_cycles} in the usual way \cite{KotSmi_ap99,GnuSmi_ap06},
\begin{equation}
  \label{eq:logF}
  \log F(\zeta) = \sum_{n} a_n \zeta^n,
  \qquad
  a_n = -\sum_{p:\ n(p)=n} \frac{A_p}{\nu_p},
\end{equation}
as a power series converging in the open unit polydisc; here
$\zeta^n=\prod_j\zeta_j^{n_j}$.  The sum in \eqref{eq:logF} is finite, so by
Lemma~\ref{lem:orbits} each $a_n$ is a polynomial in
$r_1,\ldots,r_{N-1}$.

\subsection{The trace formula}

By Definition~\ref{def:FQ}, $K$ is an FQ if for every Schwartz function
$g\in\mathcal{S}(\R)$
\begin{equation}
  \label{eq:FTtest}
  \sum_{x\in K}\hat{g}(x) = \sum_{\xi\in \hK}c_{\xi}g(\xi),
\end{equation}
with both sums converging absolutely, and $\lvert\hat\mu\rvert$ is
tempered.  Since $\mu$ is a positive measure, it is tempered if and
only if $\lvert K\cap[-R,R]\rvert$ grows at most polynomially in $R$;
similarly, $\lvert\hat\mu\rvert$ is tempered if and only if
\begin{equation}
  \label{eq:growth_def}
  \sum_{\xi\in \hK\cap[-R,R]}\lvert c_{\xi}\rvert\le CR^{m}
  \qquad\text{for all } R>1,
\end{equation}
for some $C>0$ and $m\in\N$.

For $\xi>0$ define
\begin{equation}
  \label{eq:c_xi}
  c_\xi = \sum_{p:\ \ell_p=\xi} \ell_{\bar p}\,A_p
  = -\xi \sum_{n:\ 2n\cdot\ell=\xi} a_n,
\end{equation}
where $n\cdot\ell=\sum_jn_j\ell_j$; the second equality follows from
\eqref{eq:logF} and $\ell_{\bar p} = \ell_p/\nu_p$.  By
Lemma~\ref{lem:orbits}, $c_\xi=0$ unless $\xi\in\hL_\ell$.

\begin{lemma}
  \label{lem:growth}
  There is $C>0$ such that
  \begin{equation}
    \label{eq:growth_bound}
    \sum_{0<\xi<R}\lvert c_\xi\rvert \leq C(1+R)^{N}
    \qquad\text{for all } R>0.
  \end{equation}
\end{lemma}

\begin{proof}
  We first show that, with $\lvert n\rvert=n_1+\dots+n_N$,
  \begin{equation}
    \label{eq:a_n_bound}
    \lvert a_n\rvert\leq\frac{N}{\lvert n\rvert}\qquad (n\neq0).
  \end{equation}
  Fix $\varphi\in\R^N$ and let
  $h(t)=F(te^{i\varphi_1},\ldots,te^{i\varphi_N})$.  This is a
  polynomial of degree at most $N$ with $h(0)=1$, and by
  Lemma~\ref{lem:LeeYang} it has no zeros in $\lvert t\rvert<1$, so
  $h(t)=\prod_{i=1}^{m}(1-t/t_i)$ with $m\leq N$ and
  $\lvert t_i\rvert\geq1$.  Comparing the coefficients of $t^s$ in
  $\log h(t)=-\sum_i\sum_{s\geq1}t^s/(s\,t_i^s)$ and in \eqref{eq:logF}
  gives
  \begin{equation}
    \label{eq:a_n_circle}
    \biggl\lvert\sum_{\lvert n\rvert=s}a_n e^{in\cdot\varphi}\biggr\rvert
    =\frac1s\biggl\lvert\sum_{i=1}^m t_i^{-s}\biggr\rvert\leq\frac{N}{s}.
  \end{equation}
  Squaring and averaging over $\varphi\in[0,2\pi]^N$ gives
  $\sum_{\lvert n\rvert=s}\lvert a_n\rvert^2\leq N^2/s^2$, and hence
  \eqref{eq:a_n_bound}; cf.\ \cite[Eqs.~(35)--(36)]{KurSar_jmp20}, where
  a bound of this kind is used for general Lee--Yang polynomials.

  By \eqref{eq:c_xi} and \eqref{eq:a_n_bound}, each $n$ with
  $2n\cdot\ell=\xi$ contributes at most
  $\xi N/\lvert n\rvert\leq2N\max_j\ell_j$ to $\lvert c_\xi\rvert$.  The
  number of $n\in\{0,1,\ldots\}^N$ with $2n\cdot\ell<R$ is at most
  $(1+R/(2\min_j\ell_j))^N$, which gives \eqref{eq:growth_bound}.
\end{proof}

\begin{figure}[t]
  \centering
  \includegraphics[width=0.6\textwidth]{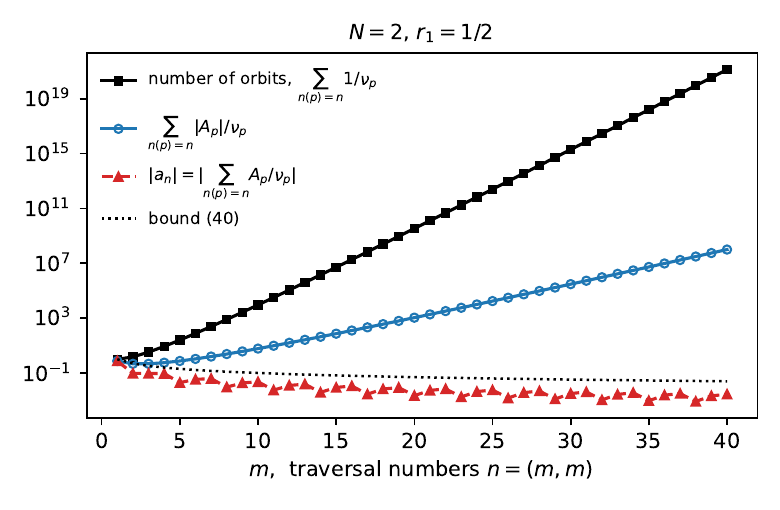}
  \caption{Cancellations in the coefficients of $\log F$ for $N=2$,
    $r_1=1/2$, and traversal numbers $n=(m,m)$: the weighted number of
    periodic orbits $\sum_{n(p)=n}1/\nu_p$ and the sum
    $\sum_{n(p)=n}\lvert A_p\rvert/\nu_p$ grow exponentially in $m$,
    while $\lvert a_n\rvert$ obeys the bound \eqref{eq:a_n_bound}
    (dotted).}
  \label{fig:cancellation}
\end{figure}

A bound of this kind cannot be obtained by estimating
$\lvert A_p\rvert$ orbit by orbit: the number of periodic orbits with
given traversal numbers grows exponentially, and the cancellations
between their amplitudes are essential; see Figure~\ref{fig:cancellation}.

\begin{proposition}[Roth--Kottos--Smilansky trace formula]
  \label{prop:trace}
  Let $\mu=\sum_{k\in K}\delta_k$.  Then, in the sense of tempered
  distributions,
  \begin{equation}
    \label{eq:trace_formula}
    \mu = \frac{L}{\pi} + \frac{1}{\pi}\sum_{\xi>0} c_\xi\cos(\xi k),
    \qquad\text{equivalently}\qquad
    \hat\mu = 2L\,\delta_0 + \sum_{\xi>0}c_\xi\,(\delta_\xi+\delta_{-\xi}).
  \end{equation}
\end{proposition}

\begin{proof}
  This is the trace formula of Roth \cite{Rot_incol84} and Kottos and
  Smilansky \cite{KotSmi_prl97,KotSmi_ap99}, see also
  \cite{GnuSmi_ap06}.  It is obtained by applying the argument
  principle to $f$, whose zeros are real and simple
  (Lemma~\ref{lem:zeros}), and expanding $\log f$ by \eqref{eq:logF}
  in the upper half-plane and by \eqref{eq:self_reciprocal} in the
  lower one; the term $2L\delta_0$ comes from the factor $e^{2ikL}$ in
  \eqref{eq:self_reciprocal}, cf.\ \cite{KurNow_jpa05,FulKucWil_jpa07}
  and \cite[Eq.~(5.5)]{BolEnd_ahp09}.  A rigorous version for vertex conditions
  without a Robin part, stated for the counting function of the zeros
  of $f$, is \cite[Thm.~3.7.5 and Rem.~3.7.6]{BerKuc_graphs};
  differentiating it in $\mathcal{S}'(\R)$ gives \eqref{eq:trace_formula},
  with Lemma~\ref{lem:growth} ensuring the convergence of the series.
  Alternatively, since $F$ is a Lee--Yang polynomial
  (Lemma~\ref{lem:LeeYang}), \eqref{eq:trace_formula} is the case
  $\xi_j=2\ell_j$ of \cite[Eq.~(29)]{KurSar_jmp20}.
\end{proof}

\section{The Delone property}
\label{sec:Delone}

\begin{figure}[t]
  \centering
  \includegraphics[width=0.95\textwidth]{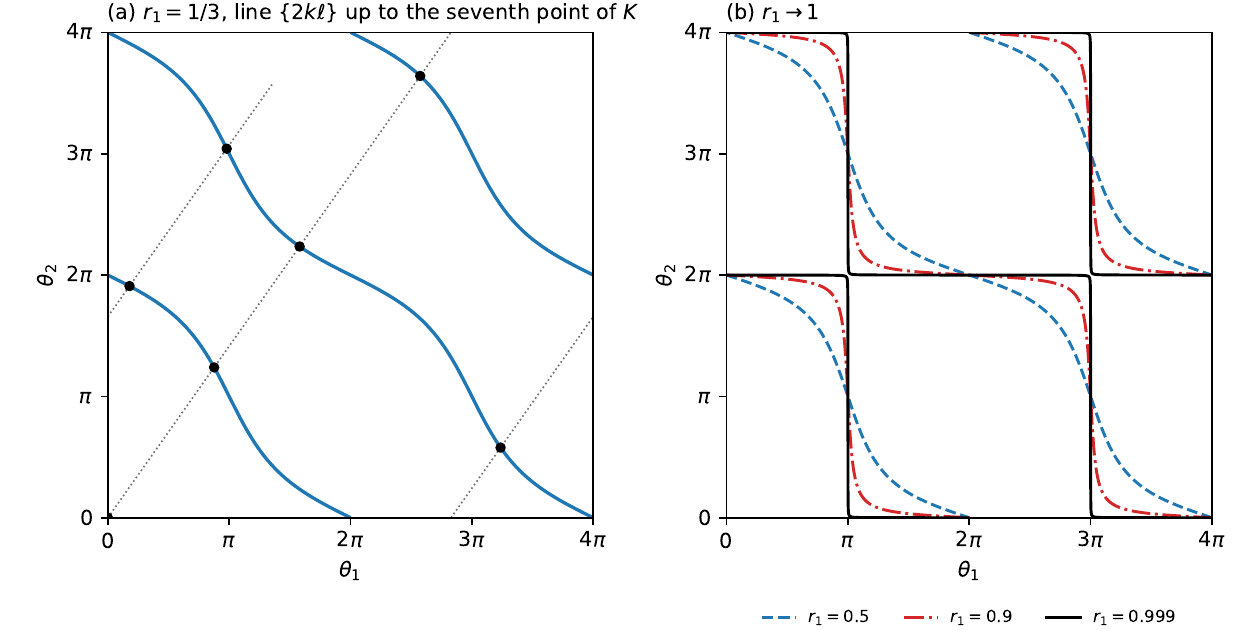}
  \caption{The curve $\Sigma$ of \eqref{eq:Sigma} for $N=2$, with $F$
    given by \eqref{eq:F_N2} and $w_1=1$, drawn on $[0,4\pi]^2$, which
    covers the torus four times.  (a) $w_2=1/2$ ($r_1=1/3$): $\Sigma$ is
    smooth, and the points of the line $\{2k\ell\}$, $\ell=(1,\sqrt2)$,
    that lie on $\Sigma$ (dots) correspond to the points of $K$.
    (b) $w_2=1/3$, $1/19$, $1/1999$ ($r_1=0.5$, $0.9$, $0.999$; line
    styles as in the legend).  As $w_2\to0$, which is not an admissible
    weight, $\Sigma$ approaches the zero set of the limit
    $F=(1+\zeta_1)(1-\zeta_2)$, the lines $\theta_1\equiv\pi$ and
    $\theta_2\equiv0 \pmod{2\pi}$, which cross.}
  \label{fig:torus}
\end{figure}

We prove Theorem~\ref{thm:main}(1) and conclude that $K$ is a Fourier
quasicrystal.  Let
\begin{equation}
  \label{eq:Sigma}
  \Sigma = \big\{\theta\in\mathbb{T}^N:\
  F(e^{i\theta_1},\ldots,e^{i\theta_N})=0\big\}.
\end{equation}
Then $K$ is the set of $k$ for which the point $2k\ell \bmod 2\pi$ of
the line $\{2k\ell\}$ lies on $\Sigma$; this is the picture of the
spectrum used by Barra and Gaspard \cite{BarGas_jsp00}, see also
\cite[Sec.~4.1]{BerWin_tams10}.  For $\theta\in\Sigma$ the line
$\{\theta+2k\ell\}$ passes through $\Sigma$ at $k=0$, that is,
$f_\theta(0)=0$ for the function $f_\theta$ of \eqref{eq:f_theta}.  By
Lemma~\ref{lem:zeros} this zero is simple: every line in a positive
direction crosses $\Sigma$ transversally, and in particular $\Sigma$
has no multiple points.  Figure~\ref{fig:torus} illustrates this for $N=2$.

\begin{proof}[Proof of Theorem~\ref{thm:main}(1)]
  By Lemma~\ref{lem:eigenphases} with $V=S$, every eigenphase of $U(k)$
  advances by at least $2\pi$ on any interval of length
  $2\pi/\min_j\ell_j$, and so passes through $2\pi\mathbb{Z}$; hence $K$
  is relatively dense.  For $\theta\in\Sigma$ let $\delta(\theta)>0$ be the
  smallest positive zero of $f_\theta$; then $\kappa'-\kappa=\delta(2\kappa\ell)$
  for consecutive points $\kappa<\kappa'$ of $K$.  The zeros of
  $f_\theta$ are real (Lemma~\ref{lem:LeeYang}) and simple
  (Lemma~\ref{lem:zeros}), so by Hurwitz's theorem
  \cite[Ch.~5, Thm.~2 and its proof]{Ahlfors_ComplexAnalysis} they
  depend continuously on $\theta$; since $0$ is a zero of $f_\theta$
  for every $\theta\in\Sigma$, $\delta$ is continuous on $\Sigma$.  As
  $\Sigma$ is compact, $\delta$ attains a positive minimum, which bounds
  the gaps in $K$ from below.
\end{proof}

The same mechanism, non-vanishing of the gradient of a Lee--Yang
polynomial on its zero set, is behind the corresponding general
statement of Alon and Vinzant, cf.\ \cite[Thm.~1.12]{AloVin_rmi24}.

For the lasso graph, the Delone property was proved by Kurasov and
Sarnak \cite[Thm.~2(iv)]{KurSar_jmp20} by a direct analysis of the
explicit curve $\Sigma$.

\begin{corollary}
  \label{cor:FQ}
  $K$ is a Fourier quasicrystal with spectrum
  \begin{equation}
    \label{eq:Khat_description}
    \hK_{\ell,w} = \{0\}\cup\{\pm\xi:\ c_\xi\neq0\}\subseteq\hL_\ell,
  \end{equation}
  and $\hL_\ell$ is independent of $w$.
\end{corollary}

\begin{proof}
  The set $\hL_\ell$ is discrete because all $\ell_j>0$, so that only
  finitely many $n$ satisfy $2n\cdot\ell<R$.  The measure $\lvert\hat\mu\rvert$ is tempered by
  Lemma~\ref{lem:growth}, and $\mu$ is tempered because $K$ is
  uniformly discrete.
\end{proof}

\section{Periodicity}
\label{sec:arithmetic}

We prove Theorem~\ref{thm:main}(2).  Recall that $r_j\neq0$ for
$1\leq j\leq N-1$, since $w_j\neq w_{j+1}$, so by
Lemma~\ref{lem:secular_poly} all coefficients $\varphi_A$ of the
monomials $\prod_{j\in A}\zeta_j$ in $F$ are non-zero.

\begin{figure}[t]
  \centering
  \includegraphics{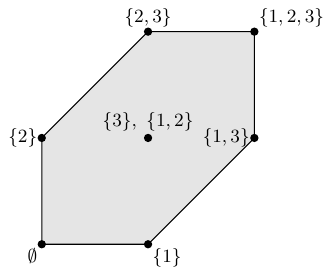}
  \caption{The zonotope $Z$ of \eqref{eq:zonotope} for $N=3$ and
    $\ell=(1,\sqrt2,1+\sqrt2)$, with $\beta=(1,\sqrt2)$, $M_1=(1,0)$,
    $M_2=(0,1)$, $M_3=(1,1)$; each point $M_A$ is labelled by the sets
    $A$.  Each vertex carries a single set, while the interior point
    $M_{\{3\}}=M_{\{1,2\}}$ carries two, whose coefficients
    $\varphi_{\{3\}}=-r_2$ and $\varphi_{\{1,2\}}=r_2$ cancel, so
    $\ell_3\notin\Lambda$.}
  \label{fig:zonotope}
\end{figure}

\begin{proof}[Proof of the periodicity criterion]
  If all $\ell_j$ lie in $\delta\mathbb{Z}$ for some $\delta>0$, then
  $f(k+\pi/\delta)=f(k)$, so $K$ is periodic.  Conversely, suppose that
  $K+\tau=K$ for some $\tau>0$.  Writing $\ell_A=\sum_{j\in A}\ell_j$ and
  grouping the terms of $f(k)=F(e^{2ik\ell_1},\ldots,e^{2ik\ell_N})$ by
  frequency, we have
  \begin{equation}
    \label{eq:f_frequencies}
    f(k)=\sum_{\lambda\in\Lambda}\Phi_\lambda e^{2ik\lambda},
    \qquad
    \Phi_\lambda=\sum_{A:\ \ell_A=\lambda}\varphi_A,
  \end{equation}
  where $\Lambda$ is the finite set of $\lambda$ with
  $\Phi_\lambda\neq0$; note that $\Phi_0=\varphi_\emptyset=1$.  By
  Lemma~\ref{lem:zeros}, $f(k+\tau)$ and $f(k)$ are entire functions of
  order~$1$ with the same zeros, all simple, so by Hadamard's
  factorisation theorem \cite[Ch.~5, Sec.~3.2]{Ahlfors_ComplexAnalysis}
  $f(k+\tau)=e^{ak+b}f(k)$ for some
  $a,b\in\mathbb{C}$.  Substituting \eqref{eq:f_frequencies} into both
  sides gives
  \begin{equation}
    \label{eq:shifted_frequencies}
    \sum_{\lambda\in\Lambda}\Phi_\lambda e^{2i\tau\lambda}\,e^{2i\lambda k}
    =\sum_{\lambda\in\Lambda}\Phi_\lambda e^{b}\,e^{(a+2i\lambda)k}.
  \end{equation}
  Since exponentials with distinct exponents are linearly independent,
  the finite sets $\{2i\lambda\}_{\lambda\in\Lambda}$ and
  $\{a+2i\lambda\}_{\lambda\in\Lambda}$ coincide, so $a=0$.  Comparing
  coefficients, $e^{2i\tau\lambda}=e^b$ for all $\lambda\in\Lambda$;
  taking $\lambda=0$ gives $e^b=1$.  Hence $f(k+\tau)=f(k)$ and each
  $\lambda\in\Lambda$ lies in $(\pi/\tau)\mathbb{Z}$.

  It remains to show that if the lengths are not pairwise
  commensurable, then $\Lambda$ contains two frequencies with an
  irrational ratio.  The natural candidates $\lambda=\ell_1,\ldots,\ell_N$ may
  fail: several sets $A$ can have the same $\ell_A$, and their
  coefficients $\varphi_A$ in \eqref{eq:f_frequencies} may cancel.  We
  therefore look for frequencies $\ell_A$ attained by a single set $A$;
  among these are the vertices of a zonotope.

  Let $\beta\in\R^d$ be a basis over $\Q$ of the $\Q$-span of
  $\ell_1,\ldots,\ell_N$, and write $\ell_j=\beta\cdot M_j$ with
  $M_j\in\Q^d$.  Since $\beta$ is linearly independent over $\Q$,
  $\ell_A=\ell_B$ if and only if $M_A=M_B$, where
  $M_A=\sum_{j\in A}M_j$.  The points $M_A$ lie in the zonotope
  \begin{equation}
    \label{eq:zonotope}
    Z=\Big\{\sum_{j=1}^Nt_jM_j:\ 0\leq t_j\leq1\Big\},
  \end{equation}
  which spans $\R^d$.  We claim that, since all $M_j\neq0$, every
  vertex $v$ of $Z$ equals $M_A$ for exactly one set $A$; see
  Figure~\ref{fig:zonotope} for an example.  Then
  $\Phi_{\ell_A}=\varphi_A\neq0$, so $\ell_A\in\Lambda$ whenever $M_A$
  is a vertex of $Z$.

  (\emph{Proof of claim.}  $Z$ is the image of the cube $[0,1]^N$ under
  the linear map $\pi(t)=\sum_jt_jM_j$.  By
  \cite[Lemma~7.10]{Ziegler_LecturesPolytopes}, the preimage of $v$ in
  $[0,1]^N$ is a face of the cube.  It contains no edge
  $\{t+se_j:\ 0\leq s\leq1\}$, since the image of such an edge is a
  segment of direction $M_j\neq0$.  So the preimage is a single vertex
  of the cube, the indicator vector $\mathbf{1}_A$ of some set $A$.
  Since $\pi(\mathbf{1}_{A})=M_{A}$, the claim follows.)

  Since $Z$ is the convex hull of its vertices
  \cite[Prop.~2.2(i)]{Ziegler_LecturesPolytopes} and spans $\R^d$, so do
  its vertices.  If $d\geq2$, there are therefore two linearly
  independent vertices $M_X$ and $M_Y$.  Then $\ell_X$ and $\ell_Y$
  belong to $\Lambda$, and $\ell_X/\ell_Y\notin\Q$, since
  $\ell_X=q\ell_Y$ with $q\in\Q$ would give $\beta\cdot(M_X-qM_Y)=0$ and
  hence $M_X=qM_Y$.  This contradicts
  $\Lambda\subset(\pi/\tau)\mathbb{Z}$.  Hence $d=1$, that
  is, the lengths are pairwise commensurable.
\end{proof}

Reading off combinatorial information from the frequencies of $f$ in
this way is in the spirit of Gutkin and Smilansky
\cite{GutSmi_jpa01}, who used the trace formula to recover a graph
with rationally independent bond lengths from its spectrum.

\section{Non-vanishing of the Fourier coefficients}
\label{sec:generic}

The coefficients $c_\xi$, unlike the set $\hL_\ell$, depend on $w$
through the scattering coefficients \eqref{eq:r_t}.  In this section we
show that, for generic $w$, none of them vanishes, which proves
Theorem~\ref{thm:main}(4).

Throughout this section we assume that $\ell_1,\ldots,\ell_N$ are
linearly independent over $\Q$.  Then $n\mapsto 2n\cdot\ell$ is
injective, and \eqref{eq:c_xi} reduces to
\begin{equation}
  \label{eq:c_xi_indep}
  c_\xi = -\xi\, a_n, \qquad \xi = 2n\cdot\ell.
\end{equation}
The amplitudes $A_p$ of the orbits contributing to $a_n$ contain the
reflection coefficients $\pm r_j$, which may have either sign, so
cancellations in $c_\xi$ are possible and do occur (see the example
after Proposition~\ref{prop:leading_term}).  To show that $a_n$ is
not identically zero as a function of $w$, we expand it in the number
of back-scatterings, following Schanz and Smilansky's periodic orbit
theory of Anderson localization on a chain \cite{SchSmi_prl00} and its
extension to regular trees \cite[Ch.~4]{Ber_thesis00}.  We need only the lowest order term of
this expansion in the reflection coefficients.

Let $n$ be supported on the run $[m,M]$ with $n_j\geq1$ there, and set
$n_j=0$ for $j\notin[m,M]$.  Consider an interior vertex $x_j$,
$1\leq j\leq N-1$.  A periodic orbit with traversal numbers $n$
arrives at $x_j$ from the left $n_j$ times and from the right
$n_{j+1}$ times, so the number $R_j$ of its reflections at $x_j$
satisfies
\begin{equation}
  \label{eq:min_reflections}
  R_j \;\geq\; d_j := \lvert n_j-n_{j+1}\rvert,
\end{equation}
with equality if and only if all reflections at $x_j$ occur on the
side with the larger traversal number.  We call an orbit
\emph{minimal} if equality holds in \eqref{eq:min_reflections} at
every interior vertex; orbit A in Figure~\ref{fig:orbits} is minimal,
while B and C are not.

\begin{lemma}
  \label{lem:minimal_orbits}
  For every $n$ as above there exists a minimal periodic orbit with
  traversal numbers $n$.
\end{lemma}

\begin{figure}[t]
  \centering
  \includegraphics[width=0.9\textwidth]{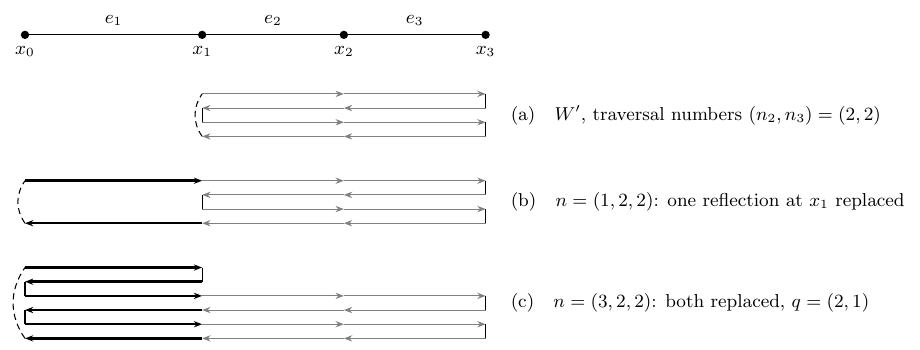}
  \caption{The induction step in the proof of
    Lemma~\ref{lem:minimal_orbits}, drawn as in Figure~\ref{fig:orbits},
    with $m=1$.  (a) A minimal orbit $W'$ on $e_2,e_3$.  (b) The case
    $n_1\leq n_2$: one reflection of $W'$ at $x_1$ is replaced by an
    excursion into $e_1$.  (c) The case $n_1>n_2$: both reflections are
    replaced, the first excursion bouncing $q_1=2$ times along $e_1$.
    The inserted excursions are drawn thick; the dashed line is the
    reflection that closes the orbit.}
  \label{fig:induction}
\end{figure}

\begin{proof}
  Induction on $M-m$.  If $m=M$, take the orbit bouncing $n_M$ times
  on $e_M$.  Otherwise let $W'$ be a minimal orbit for
  $(n_{m+1},\ldots,n_M)$; it arrives at $x_m$ from the right $n_{m+1}$
  times and reflects each time.  If $n_m\leq n_{m+1}$, replace $n_m$ of
  these reflections by an excursion that transmits into $e_m$, reflects
  at $x_{m-1}$ and transmits back into $e_{m+1}$.  If $n_m>n_{m+1}$,
  replace each of the $n_{m+1}$ reflections by an excursion that
  transmits into $e_m$, bounces $q_i\geq1$ times along $e_m$ (reflecting
  from the left at $x_m$ in between) and transmits back, with
  $q_1+\dots+q_{n_{m+1}}=n_m$.  In both cases the new orbit is minimal
  with traversal numbers $n$; see Figure~\ref{fig:induction}.
\end{proof}

In \cite[Eq.~(8)]{SchSmi_prl00} the sum over the orbits with given
traversal numbers factorises over the vertices of the chain; in
particular, up to normalisation, the number of minimal orbits is a
product of binomial coefficients, one for each vertex.  We only need
its positivity.

\begin{proposition}
  \label{prop:leading_term}
  As $r=(r_1,\ldots,r_{N-1})\to0$,
  \begin{equation}
    \label{eq:leading_term}
    a_n=-\sigma(n)\,\kappa(n)\prod_{j=1}^{N-1}r_j^{d_j}\,\bigl(1+o(1)\bigr),
    \qquad
    \kappa(n) = \sum_{p\ \mathrm{minimal},\ n(p)=n}\frac{1}{\nu_p} > 0,
  \end{equation}
  where $\sigma(n)\in\{\pm1\}$ depends only on $n$.  In particular,
  $a_n$ is not identically zero.
\end{proposition}

\begin{proof}
  By \eqref{eq:logF}, $a_n=-\sum_{n(p)=n}A_p/\nu_p$.  The amplitude of
  an orbit is
  \begin{equation}
    \label{eq:Ap_reflections}
    A_p = \pm\prod_{j=1}^{N-1} r_j^{R_j}\,(1-r_j^2)^{T_j},
  \end{equation}
  where $T_j$ is the number of transmissions through $x_j$ in each
  direction.  By \eqref{eq:min_reflections}, $A_p/\prod_jr_j^{d_j}$
  vanishes at $r=0$ unless $p$ is minimal, in which case it equals
  $\sigma(n)$ there, since every reflection at $x_j$ then occurs from
  the left (coefficient $r_j$) if $n_j>n_{j+1}$ and from the right
  (coefficient $-r_j$) if $n_j<n_{j+1}$, and the numbers of Dirichlet
  reflections are $n_1$ (if $m=1$) and $n_N$ (if $M=N$); so there are
  no cancellations, and Lemma~\ref{lem:minimal_orbits} gives
  $\kappa(n)>0$.
\end{proof}

For example, for $N=2$ the exact coefficients are
\begin{equation}
  \label{eq:a_N2_examples}
  a_{(2,2)} = \tfrac12(1-r_1^2)(3r_1^2-1), \qquad
  a_{(2,3)} = r_1(1-r_1^2)(2r_1^2-1),
\end{equation}
in agreement with
\eqref{eq:leading_term}.  These vanish at $r_1=\pm1/\sqrt3$ and
$r_1=\pm1/\sqrt2$ respectively, so individual coefficients $c_\xi$
do vanish for some weights.

\begin{corollary}
  \label{cor:generic}
  There is a countable union $E$ of closed, nowhere dense, measure-zero
  subsets of $(0,\infty)^N$, invariant under $w\mapsto\lambda w$,
  $\lambda>0$, such that $\hK_{\ell,w}=\hL_\ell$ for every $w\notin E$
  and every $\ell$ with $\ell_1,\ldots,\ell_N$ linearly independent
  over $\Q$.
\end{corollary}

\begin{proof}
  By \eqref{eq:r_t}, after clearing the denominators
  $(w_j+w_{j+1})$, each $a_n$ becomes a polynomial $P_n(w)$.  It is not
  identically zero, since $w\mapsto r$ maps $(0,\infty)^N$ onto
  $(-1,1)^{N-1}$ and $a_n$ is a non-zero polynomial in $r$
  (Proposition~\ref{prop:leading_term}).  The zero set of a non-zero
  polynomial is closed, nowhere dense and of measure zero.  Let $E$ be
  the union of these zero sets over all $n$; it does not depend on
  $\ell$, and it is invariant under scaling of $w$, since $r$ depends
  only on the ratios $w_j/w_{j+1}$.  Off $E$, every $c_\xi$ with
  $\xi\in\hL_\ell\setminus\{0\}$ is non-zero by \eqref{eq:c_xi_indep};
  and $c_0=2L\neq0$.
\end{proof}

\begin{remark}
  \label{rem:E_dense}
  Here ``probability~$1$'' refers to any distribution of $w$ that has a
  density with respect to Lebesgue measure.  The exceptional set $E$
  is small in measure and in category, but numerical evidence suggests
  that it is dense.
\end{remark}

The assumption of rational independence cannot be dropped entirely.  For
$N=2$ and $\ell_1=\ell_2$ we get $F(\zeta,\zeta)=1-\zeta^2$ for all $w$, so $c_\xi=0$ for all
$\xi\in 2\ell_1(2\mathbb{Z}+1)$, although these $\xi$ belong to $\hL_\ell$.

\bibliography{additional,bk_bibl}
\bibliographystyle{siam}

\end{document}